\documentclass[12pt,a4paper]{article}
\usepackage[margin=25mm]{geometry}
\usepackage{mathptmx}
\usepackage{amsmath}
\usepackage{setspace}
\usepackage{xurl}
\newcommand{\kb}{\bar{k}}

\begin{document}

\noindent\textbf{From two image-forming positions to an empirical lens model}

\noindent Kazumasa Kushida$^{*}$

\noindent {\small Department of Educational Collaboration, Osaka Kyoiku University, Kashiwara, Osaka 582-8582, Japan}

\begingroup\renewcommand{\thefootnote}{\fnsymbol{footnote}}\footnotetext[1]{E-mail: kkushi@cc.osaka-kyoiku.ac.jp}\endgroup

\medskip
\noindent\textbf{Abstract}

\noindent We present a converging-lens activity that starts from observation rather than from the thin-lens equation. In a preliminary experiment, a real image forms on a screen at two lens positions for a fixed source--screen distance $L$. From this observation, the two positions, $\alpha_1$ and $\alpha_2$, are hypothesized to be the real roots of a single quadratic equation. Under this hypothesis, students construct an empirical model relating $\alpha_1$ and $\alpha_2$, test it against data not used in its construction, and interpret it empirically by deriving from the discriminant the range that $L$ must satisfy. Geometrical optics is then introduced to examine this interpretation, showing that this range corresponds to the condition $L \ge 4f$ for a lens of focal length $f$; the focal length is obtained from the same data by Bessel's method.

\medskip
\noindent\textbf{1. Introduction}

Converging-lens experiments in introductory laboratories are usually organized around the thin-lens equation. Graphical analyses derived from it, such as plotting the product of the object and image distances against their sum to obtain the focal length, are widely used [1, 2]. In these activities, the theory comes first, and the data serve to confirm it or to extract a parameter from it. Whitaker [3] instead obtained the lens equation from measurements, by analogy with the combination of two lenses, before introducing ray diagrams.

The present activity also reverses the usual order. From a preliminary observation, the two lens positions forming a real image at a fixed source--screen distance $L$ are hypothesized to be the real roots of a single quadratic equation, and students construct an empirical model of the two positions under this hypothesis. The model is tested against data not used in its construction and interpreted empirically. Only then is geometrical optics introduced to examine this interpretation.

\medskip
\noindent\textbf{2. Classroom context}

The activity has been implemented in an introductory physics laboratory class of 30 students at Osaka Kyoiku University over two 90-minute sessions. Each group uses two converging lenses, A and B, with different nominal focal lengths of 10 and 15~cm, respectively, and measures 10 values of $L$ for each lens. The positions of the lens and the screen are measured from the light source. A lesson plan and the data are given in the supplementary material.

\medskip
\noindent\textbf{3. The activity}

\noindent\textbf{Preliminary observation.} With the light source and the screen fixed, students move the lens between them and find that a real image forms at no more than two lens positions. Measurements are then made only at values of $L$ for which the two positions are clearly separated.

\noindent\textbf{Hypothesis and recording.} The instructor proposes treating the two positions $\alpha_{1i}$ and $\alpha_{2i}$ as the real roots of a single quadratic equation and instructs students to record their sum and product for each $L_i$. If their sum and product are known as multiples of $L$, the two positions themselves can be expressed in terms of $L$. Students therefore calculate
\begin{equation}
k_{1i} = \frac{\alpha_{1i} + \alpha_{2i}}{L_i}, \qquad k_{2i} = \frac{\alpha_{1i}\,\alpha_{2i}}{L_i}.
\end{equation}

\noindent\textbf{Empirical model and predictive test.} For data taken by the author, the relative standard deviation of $k_{1i}$ is 0.3\% and that of $k_{2i}$ is about 1\%. Within this scatter, students regard both as constant over the range of $L$ used and represent them by their means, $\kb_1$ and $\kb_2$. Replacing $k_{1i}$ and $k_{2i}$ by these means gives $\alpha_1 + \alpha_2 = \kb_1 L$ and $\alpha_1\alpha_2 = \kb_2 L$. Dividing the first by the second yields the empirical model
\begin{equation}
\frac{1}{\alpha_1} + \frac{1}{\alpha_2} = \frac{1}{\kb_2/\kb_1}.
\end{equation}
Students construct the model from seven of the 10 values of $L$, once from the seven smallest and once from the seven largest. For the same data, $\kb_2/\kb_1$ is 10.07~cm for lens A and 15.97--16.02~cm for lens B (table~1). At this stage, $\kb_1$ and $\kb_2$ simply characterize the data; their physical meaning is deliberately left open. To assess whether the model has predictive capability beyond curve fitting, each model is tested at the remaining three values of $L$ by comparing $\kb_2/\kb_1$ with the measured $(1/\alpha_1 + 1/\alpha_2)^{-1}$. For both lenses, the two agree within 2\% for extrapolation to larger $L$ and within 1\% for extrapolation to smaller $L$. The largest deviations for the data used in constructing the models are similar, 0.7--1.8\%.

\noindent\textbf{Empirical interpretation.} Since $\alpha_1$ and $\alpha_2$ are then the real roots of $x^2 - \kb_1 L x + \kb_2 L = 0$, the discriminant gives, without reference to optics, the range that $L$ must satisfy, $L \ge 4\kb_2/\kb_1^2$, that is, $L \ge 40.8$--40.9~cm for lens A and $L \ge 64.3$--64.5~cm for lens B.

\medskip
\begin{center}
\begin{minipage}{\textwidth}
\singlespacing
\noindent Table 1. Coefficients, $\kb_1$, $\kb_2$ and $\kb_2/\kb_1$, of the empirical model (mean $\pm$ standard error) constructed from seven values of $L$, the resulting lower limit of $L$, $4\kb_2/\kb_1^2$, and the largest deviation of the measured $(1/\alpha_1 + 1/\alpha_2)^{-1}$ from $\kb_2/\kb_1$ at the remaining three values.

\smallskip
\centering\small
\begin{tabular}{cccccccc}
\hline
Lens & $L$ for model & $\kb_1$ & $\kb_2$ & $\kb_2/\kb_1$ & $4\kb_2/\kb_1^2$ & Test $L$ & Largest \\
 & (cm) & & (cm) & (cm) & (cm) & (cm) & deviation \\
\hline
A & 45--80 & $0.985 \pm 0.001$ & $9.92 \pm 0.03$ & $10.07 \pm 0.02$ & 40.9 & 90--110 & 1.9\% \\
A & 60--110 & $0.988 \pm 0.001$ & $9.95 \pm 0.04$ & $10.07 \pm 0.04$ & 40.8 & 45--55 & 0.7\% \\
B & 70--100 & $0.993 \pm 0.001$ & $15.90 \pm 0.05$ & $16.02 \pm 0.03$ & 64.5 & 106--115 & 1.6\% \\
B & 85--115 & $0.993 \pm 0.001$ & $15.86 \pm 0.06$ & $15.97 \pm 0.05$ & 64.3 & 70--80 & 0.8\% \\
\hline
\end{tabular}
\end{minipage}
\end{center}

\medskip
\noindent\textbf{4. Introduction of geometrical optics}

In the post-experimental discussion, led by the instructor, geometrical optics is introduced to examine the empirical interpretation. By the reversibility of light paths, the object and image distances at one lens position are interchanged at the other. The two positions are therefore symmetric about the midpoint between source and screen, so that ideally $\alpha_1 + \alpha_2 = L$. With the thin-lens equation, the two positions are then the roots of $x^2 - Lx + fL = 0$ [4]: theoretically, $k_1 = 1$ and $k_2 = f$ at every $L$, and $L \ge 4f$. Students find that the empirical range of $L$ corresponds to this theoretical condition. The measured $\kb_1$, however, differs from 1 beyond its standard error (table~1), so the empirical parameter $\kb_2/\kb_1$ should not be taken as the focal length. For data taken in this way, the focal length is obtained by Bessel's method, $f = (L^2 - d^2)/(4L)$ with $d = \alpha_2 - \alpha_1$: $f = 10.39 \pm 0.03$~cm for lens A and $16.20 \pm 0.02$~cm for lens B.

\medskip
\noindent\textbf{5. Conclusions}

The activity requires no additional apparatus, and its mathematics is limited to sums, products, ratios, means and the discriminant of a quadratic equation. Its effect on student learning has not yet been evaluated.

\medskip
\noindent\textbf{Author note}\par\nopagebreak

\noindent In this version (version 2), the standard errors of $\kb_2/\kb_1$ in table~1 have been corrected; those in version 1 neglected the covariance between $\kb_1$ and $\kb_2$. The text has been revised, reference [3] has been added, and the supplementary material has been reorganized as a lesson plan with the data. The data, the mean values and the conclusions are unchanged.

\medskip
\noindent\textbf{Declarations}\par\nopagebreak

\noindent Conflict of interest: The author has no conflicts of interest to declare.

\noindent Funding: This work was supported by JSPS KAKENHI Grant Number JP26K06064.

\noindent Data availability: The data that support the findings of this study are included in the supplementary material.

\noindent Ethics statement: Ethical approval was not required, as no data were collected from students; all data reported were taken by the author.

\medskip
\noindent\textbf{References}

\begin{singlespace}\begin{list}{}{\setlength{\leftmargin}{2em}\setlength{\itemindent}{-2em}\setlength{\labelwidth}{0pt}\setlength{\itemsep}{3pt}}
\item[] [1] The College Board 2015 \textit{AP Physics 1 and 2 Inquiry-Based Lab Investigations: A Teacher's Manual} (New York: The College Board) Investigation 7: Geometric Optics, pp 253--65
\item[] [2] Abdullah R H 2026 A vertical liquid-lens configuration for determining focal length and refractive index using multiple representations of the thin-lens equation \textit{Rev. Bras. Ensino F\'{\i}s.} \textbf{48} e20260281 (doi:10.1590/1806-9126-RBEF-2026-0281)
\item[] [3] Whitaker R J 2011 A heuristic approach to the lens equation \textit{Phys. Educ.} \textbf{46} 97--9 (\url{doi:10.1088/0031-9120/46/1/012})
\item[] [4] University of Toronto 2023 PHY385 Module 3: The Thin Lens Equation, Student Guide \textit{Physics Practicals} \url{https://practicals.physics.utoronto.ca/practicals/document/85/} (accessed 8 December 2026)
\end{list}\end{singlespace}

\clearpage
\begin{center}
\textbf{SUPPLEMENTARY MATERIAL for}\\
\textbf{``From two image-forming positions to an empirical lens model''}

\medskip
Kazumasa Kushida

{\small Department of Educational Collaboration, Osaka Kyoiku University,\\ Kashiwara, Osaka 582-8582, Japan}
\end{center}

\bigskip
\noindent\textbf{S1. Lesson plan}

\noindent\textbf{Objective.} To construct an empirical model of the two image-forming lens positions, test it and interpret it empirically, and only then to examine this interpretation with geometrical optics.

\noindent\textbf{Prerequisites.} The sum and product of the roots of a quadratic equation, and its discriminant. No knowledge of geometrical optics is assumed.

\noindent\textbf{Materials (per group).} A light source, two converging lenses (A and B), a screen and a scale. The light source, one of the lenses and the screen are placed along the scale.

\noindent\textbf{Symbols.} $L$ is the distance from the light source to the screen. $\alpha_1$ and $\alpha_2$ ($\alpha_1 < \alpha_2$) are the distances from the light source to the lens at the two positions where a real image forms on the screen. The subscript $i$ ($i = 1, 2, \ldots, 10$) denotes the $i$th value of $L$, so that $\alpha_{1i}$ and $\alpha_{2i}$ are the two positions at $L_i$.

\noindent\textbf{Time.} Two 90-minute sessions. The times given below are approximate.

\noindent The steps follow sections 3 and 4 of the article. A guiding question is given for each step, and details are added only where the article does not give them.

\medskip
\noindent\textbf{First session}

\noindent\textbf{Step 1. Preliminary observation} (10 min): \textit{At how many lens positions does a real image form?}

\noindent\textbf{Step 2. Measurement} (50 min): \textit{What happens to the two positions as $L$ decreases?} For each lens, choose 10 values of $L$, starting from the largest and decreasing, and record $\alpha_{1i}$ and $\alpha_{2i}$ for each $L_i$. This order is proposed because the two positions approach each other as $L$ decreases; measurements can then be stopped when the two positions are no longer clearly separated, without searching for the smallest value of $L$ at which a real image forms.

\noindent\textbf{Step 3. Hypothesis and recording} (30 min): \textit{What multiples of $L$ are the sum and the product of the two positions?}

\medskip
\noindent\textbf{Second session}

\noindent\textbf{Step 4. Empirical model} (20 min): \textit{Can $k_{1i}$ and $k_{2i}$ be regarded as constant?} The standard errors of their means are calculated as described in section~S2.

\noindent\textbf{Step 5. Predictive test} (15 min): \textit{Does the model predict data not used in its construction?} At each of the three values of $L$ not used in constructing the model, calculate the relative deviation
\begin{equation*}
\frac{(1/\alpha_{1i} + 1/\alpha_{2i})^{-1} - \kb_2/\kb_1}{\kb_2/\kb_1}.
\end{equation*}

\noindent\textbf{Step 6. Range of \textit{L}} (15 min): \textit{Is there a smallest $L$ at which a real image can form?}

\noindent\textbf{Step 7. Post-experimental discussion} (40 min): \textit{What does geometrical optics say about the model and the range of $L$?}

\bigskip
\noindent\textbf{S2. Data}

The data were taken by the author and are those summarized in table~1 of the article. Derived quantities are given to the precision needed to reproduce the values in the article.

The standard error (SE) of each mean is $\mathrm{SD}/\sqrt{n}$, where SD is the standard deviation and $n$ is the number of values of $L$ used: $n = 7$ for the coefficients in table~1 of the article and $n = 10$ for the focal lengths in section~4. The SE of $\kb_2/\kb_1$ is calculated in the same way from the values of $k_{2i}/k_{1i} = (1/\alpha_{1i} + 1/\alpha_{2i})^{-1}$; to first order, this equals the SE obtained by propagating those of $\kb_1$ and $\kb_2$ with their covariance.

The last column of tables~S1 and S2 gives the focal length at each $L$ by Bessel's method, with $d = \alpha_2 - \alpha_1$; its mean $\pm$ SE over the 10 values of $L$ is $10.39 \pm 0.03$~cm for lens A and $16.20 \pm 0.02$~cm for lens B.

\begin{center}\begin{minipage}{\textwidth}\singlespacing\noindent Table S1. Measured positions and derived quantities for lens A.

\smallskip\centering\footnotesize
\begin{tabular}{rrrrrrrrr}\hline
$L$ & $\alpha_1$ & $\alpha_2$ & $\alpha_1+\alpha_2$ & $\alpha_1\alpha_2$ & $k_{1i}$ & $k_{2i}$ & $(1/\alpha_1+1/\alpha_2)^{-1}$ & $(L^2-d^2)/(4L)$ \\
(cm) & (cm) & (cm) & (cm) & (cm$^2$) & & (cm) & (cm) & (cm) \\\hline
110 & 11.0 & 97.6 & 108.6 & 1073.60 & 0.9873 & 9.760 & 9.886 & 10.456 \\
100 & 11.3 & 87.9 & 99.2 & 993.27 & 0.9920 & 9.933 & 10.013 & 10.331 \\
90 & 11.7 & 77.3 & 89.0 & 904.41 & 0.9889 & 10.049 & 10.162 & 10.546 \\
80 & 12.0 & 67.0 & 79.0 & 804.00 & 0.9875 & 10.050 & 10.177 & 10.547 \\
70 & 12.3 & 56.9 & 69.2 & 699.87 & 0.9886 & 9.998 & 10.114 & 10.396 \\
65 & 12.5 & 51.5 & 64.0 & 643.75 & 0.9846 & 9.904 & 10.059 & 10.400 \\
60 & 12.9 & 46.2 & 59.1 & 595.98 & 0.9850 & 9.933 & 10.084 & 10.380 \\
55 & 13.3 & 40.9 & 54.2 & 543.97 & 0.9855 & 9.890 & 10.036 & 10.287 \\
50 & 14.0 & 35.0 & 49.0 & 490.00 & 0.9800 & 9.800 & 10.000 & 10.295 \\
45 & 15.4 & 28.8 & 44.2 & 443.52 & 0.9822 & 9.856 & 10.034 & 10.252 \\
\hline\end{tabular}\end{minipage}\end{center}

\begin{center}\begin{minipage}{\textwidth}\singlespacing\noindent Table S2. Measured positions and derived quantities for lens B.

\smallskip\centering\footnotesize
\begin{tabular}{rrrrrrrrr}\hline
$L$ & $\alpha_1$ & $\alpha_2$ & $\alpha_1+\alpha_2$ & $\alpha_1\alpha_2$ & $k_{1i}$ & $k_{2i}$ & $(1/\alpha_1+1/\alpha_2)^{-1}$ & $(L^2-d^2)/(4L)$ \\
(cm) & (cm) & (cm) & (cm) & (cm$^2$) & & (cm) & (cm) & (cm) \\\hline
115 & 18.9 & 94.7 & 113.6 & 1789.83 & 0.9878 & 15.564 & 15.756 & 16.259 \\
110 & 19.3 & 89.6 & 108.9 & 1729.28 & 0.9900 & 15.721 & 15.880 & 16.268 \\
106 & 19.6 & 86.0 & 105.6 & 1685.60 & 0.9962 & 15.902 & 15.962 & 16.102 \\
100 & 20.0 & 79.3 & 99.3 & 1586.00 & 0.9930 & 15.860 & 15.972 & 16.209 \\
95 & 20.6 & 74.0 & 94.6 & 1524.40 & 0.9958 & 16.046 & 16.114 & 16.246 \\
90 & 21.0 & 68.6 & 89.6 & 1440.60 & 0.9956 & 16.007 & 16.078 & 16.206 \\
85 & 21.5 & 62.9 & 84.4 & 1352.35 & 0.9929 & 15.910 & 16.023 & 16.209 \\
80 & 22.4 & 57.2 & 79.6 & 1281.28 & 0.9950 & 16.016 & 16.096 & 16.215 \\
75 & 23.1 & 51.0 & 74.1 & 1178.10 & 0.9880 & 15.708 & 15.899 & 16.155 \\
70 & 24.9 & 44.3 & 69.2 & 1103.07 & 0.9886 & 15.758 & 15.940 & 16.156 \\
\hline\end{tabular}\end{minipage}\end{center}

\begin{center}\begin{minipage}{\textwidth}\singlespacing\noindent Table S3. Predictive tests. For each model, constructed from seven values of $L$, the measured $(1/\alpha_1 + 1/\alpha_2)^{-1}$ at the three test values is compared with $\kb_2/\kb_1$. The largest deviation, in magnitude, for the seven values used in constructing the model is also given.

\smallskip\centering\footnotesize
\begin{tabular}{ccccccc}\hline
 & \multicolumn{3}{c}{Model} & \multicolumn{3}{c}{Test} \\ \cline{2-4}\cline{5-7}
Lens & $L$ (cm) & $\kb_2/\kb_1$ (cm) & Largest deviation (\%) & $L$ (cm) & $(1/\alpha_1 + 1/\alpha_2)^{-1}$ (cm) & Deviation (\%) \\\hline
A & 45--80 & 10.072 & $+1.04$ & 90 & 10.162 & $+0.89$ \\
A & 45--80 & 10.072 & $+1.04$ & 100 & 10.013 & $-0.59$ \\
A & 45--80 & 10.072 & $+1.04$ & 110 & 9.886 & $-1.85$ \\
A & 60--110 & 10.071 & $-1.83$ & 45 & 10.034 & $-0.36$ \\
A & 60--110 & 10.071 & $-1.83$ & 50 & 10.000 & $-0.70$ \\
A & 60--110 & 10.071 & $-1.83$ & 55 & 10.036 & $-0.34$ \\
B & 70--100 & 16.018 & $-0.74$ & 106 & 15.962 & $-0.35$ \\
B & 70--100 & 16.018 & $-0.74$ & 110 & 15.880 & $-0.86$ \\
B & 70--100 & 16.018 & $-0.74$ & 115 & 15.756 & $-1.64$ \\
B & 85--115 & 15.969 & $-1.34$ & 70 & 15.940 & $-0.18$ \\
B & 85--115 & 15.969 & $-1.34$ & 75 & 15.899 & $-0.44$ \\
B & 85--115 & 15.969 & $-1.34$ & 80 & 16.096 & $+0.80$ \\
\hline\end{tabular}\end{minipage}\end{center}

\end{document}